\documentclass[12pt]{article}

\usepackage[a4paper,top=2.5cm,bottom=2.5cm,left=2.5cm,right=2.5cm,marginparwidth=1.75cm]{geometry}
\usepackage{lineno}
\usepackage{natbib}
\usepackage{amssymb}
\usepackage{bm}
\usepackage{authblk}
\usepackage{amsmath}
\usepackage{amsthm}
\usepackage{epsfig}
\usepackage{graphicx}
\usepackage{graphics}
\usepackage{float}
\usepackage{subfigure}
\usepackage{multirow}
\usepackage{color}
\usepackage[normalem]{ulem} 
\usepackage{makeidx}
\usepackage{xspace}
\usepackage{wrapfig}
\usepackage{setspace}
\usepackage{kotex}
\usepackage{url}
\usepackage{makecell}
\usepackage{booktabs,tabularx,array}
\usepackage{placeins}
\renewcommand{\arraystretch}{1.10}
\graphicspath{{./}{figures/}}
\makeindex

\newcommand{\xb}{{\bm{x}}}

\newcommand{\betab}{{\bm{\beta}}}

\newcommand{\Thetab}{{\bm{\Theta}}}

\providecommand{\keywords}[1]
{
  \small	
  \textbf{\textit{Keywords: }} #1
}

\newcommand{\draftnote}[1]{}

\begin{document}

\title{Component-specific variable selection in restaurant survival analysis using a penalized finite mixture of accelerated failure-time models}

\author[1,\textdagger]{Junho Ahn}
\author[1,\textdagger]{Byungji Choi}
\author[1,*]{Sangkon Oh}

\affil[1]{Department of Statistics and Data Science,
Pukyong National University}
\affil[*]{E-mail: ohsangkon@pknu.ac.kr}

\date{}

\maketitle

\begingroup
\renewcommand{\thefootnote}{\fnsymbol{footnote}}
\footnotetext[2]{These authors contributed equally
to this work.}
\endgroup

\date{}

\maketitle

\begin{abstract}
Understanding the factors associated with the early-stage survival of restaurants is important for small-business sustainability and the management of local commercial districts. This study examines how establishment-level characteristics and neighborhood conditions are associated with restaurant operating duration in Busan, South Korea. We construct a right-censored dataset of 5,773 restaurants that opened during 2021--2022, with follow-up until June 30, 2025, by linking administrative records with neighborhood-level variables. To account for latent heterogeneity, we employ a penalized finite mixture of accelerated failure-time models that allows component-specific variable selection.
The three-component model selected under the smoothly clipped absolute deviation (SCAD) penalty exhibits nested active sets across the latent components. Business size is positively associated with operating duration in two components, with a substantially stronger association in one component. Several neighborhood characteristics that are not statistically significant in the conventional Cox regression are selected in the component with the highest observed closure proportion. These findings highlight heterogeneous patterns of covariate associations with
restaurant survival that may be obscured by a common regression structure.
\end{abstract}


\section{Introduction}

Restaurants are important components of urban economies and neighborhood commercial life. Their survival is associated with establishment-level characteristics, including business size, category, managerial resources,
and operational strategy, as well as local demand, accessibility, competition, and neighborhood socioeconomic conditions
\citep{bruderl1992survival,tveteras2000survival,fotopoulos2000location,
cefis2005matter,buenstorf2007no,renski2011external}.
Previous studies have examined restaurant survival in relation to urban spatial conditions, commercial districts, pedestrian location
characteristics, and gentrification
\citep{kim2019survival,cho2023survival,son2023analysis,kim2025commercial}.
From a statistical perspective, the analysis of firm survival requires careful consideration of censoring and truncation arising from the sampling and observation schemes \citep{sieg2025censored,scholz2026left}.
By focusing on newly established restaurants, we examine survival from the beginning of business operation. Since some restaurants remain active at the end of follow-up, their operating durations are subject to right censoring. The Cox proportional hazards model
\citep{cox1972regression} and accelerated failure-time (AFT) model \citep{wei1992accelerated} provide natural frameworks for analyzing such data.

In their conventional formulations, however, these models impose a common regression structure across establishments, which may obscure heterogeneity in covariate associations with restaurant survival. Restaurants may belong to unobserved subpopulations characterized by different regression relationships between covariates and operating duration. For example, a neighborhood characteristic may be associated with operating duration in one subpopulation but not in another. Moreover, these subpopulations need not coincide with predefined restaurant categories or administrative districts. Identifying such latent subpopulations is closely related to regression clustering, which aims to identify groups of observations characterized by distinct regression models rather than simply by similarities in the observed covariates \citep{desarbo1988maximum,hennig2000identifiability,oh2023merging}. Finite mixture models provide a natural framework for this purpose \citep{mclachlan2000finite}, and mixtures of AFT models extend this approach to survival data by accommodating heterogeneous regression structures in the presence of right censoring.

Latent subpopulations may differ not only in the magnitude of covariate associations but also in the set of covariates associated with operating duration. Component-specific variable selection provides a useful
approach to identifying such heterogeneous regression
structures.
However, this task is challenging because the number of regression coefficients increases with the mixture order and component memberships are unobserved. Penalized likelihood provides a framework for simultaneous variable selection and parameter estimation.
\citet{khalili2007variable} developed a penalized approach for finite mixtures of regression models,
with variable-selection consistency under suitable conditions. Subsequent work considered high-dimensional normal linear mixtures \citep{khalili2011feature} and a diverging number of parameters \citep{khalili2013regularization}. Common penalties include the least absolute shrinkage and selection operator (LASSO) \citep{tibshirani1996regression}, adaptive LASSO \citep{zou2006adaptive}, the smoothly clipped absolute deviation (SCAD) penalty \citep{fan2001variable}, the minimax concave penalty (MCP) \citep{zhang2010nearly}, and the smooth integration of counting and absolute deviation (SICA) penalty \citep{lv2009unified}. Building on this literature, \citet{shokoohi2019capturing} developed a penalized finite mixture of AFT models for
component-specific variable selection with right-censored data, implemented in the \texttt{fmrs}
package \citep{shokoohi2024fmrs}.

This study investigates the early-stage survival of restaurants in Busan, South Korea. The city encompasses diverse urban settings, including commercial centers, residential neighborhoods, university areas, tourism-oriented areas, and port and industrial zones,
providing an informative setting for studying heterogeneity in restaurant survival. We construct a dataset of 5,773 restaurants that opened during 2021--2022 and were followed until June 30, 2025,
combining administrative records with additional establishment-level information and neighborhood-level covariates.
We first conduct a conventional Cox analysis as a benchmark and then apply penalized finite mixture of AFT models to investigate which covariates are associated with operating duration and how these associations vary across latent components. Our analysis is exploratory in the sense that neither the number of latent subpopulations nor their component-specific active sets is specified a priori.

The remainder of this paper is organized as follows.
Section 2 describes the data, and Section 3 presents the statistical methodology. Section 4 discusses practical aspects of model fitting and selection. Section 5 presents the empirical results, and Section 6 discusses the main findings, limitations, and directions for future research.

\section{Data description}
\subsection{Construction of restaurant-level survival data}

This study uses establishment-level restaurant licensing and closure records from the Local Administration Permit and License Data service provided by the Ministry of the Interior and Safety of Korea.
The records contain information on restaurant openings, operating status, and closure dates. To investigate early-stage business survival, we focus on a cohort of general restaurants in Busan that opened during
2021--2022, with follow-up until June 30, 2025. Restricting the opening period to two consecutive years limits variation in calendar time at entry while allowing us to examine the first few years of business
operation.

The licensing records were filtered by business type, opening date, and location. Because the original administrative records lacked detailed establishment-level information, we collected additional information using restaurant addresses and external map platforms,
examining street-view images, storefront signs, and menus where available to identify restaurant categories and verify operating status. Delivery-only kitchens, shared kitchens, non-standard restaurant records, establishments whose category or operating status could not be reliably verified, and records with missing
neighborhood-level covariates were excluded. The final analytic dataset comprises 5,773 restaurant establishments located in 200 administrative neighborhood units in Busan. 

For each establishment, operating duration was measured in days from the recorded opening date to the closure date for restaurants that closed during the follow-up period, or to June 30, 2025, for those that remained active. The event indicator was coded as 1 for closure
and 0 for administrative right censoring. We consider restaurant closure as the event of interest without distinguishing between causes, as the available records do not provide this information.
Of the 5,773 establishments, 1,714 (29.69\%) had closed by the end of follow-up, while 4,059 (70.31\%) were right censored.

The establishment-level covariates include business size and restaurant category. Business size is measured by floor area in square meters, and restaurants are grouped into five categories:
bars, cafes and desserts, foreign food, light meals, and Korean food. 
In the regression models, restaurant category is represented by four indicator variables, with light meals as the reference category.
Table~\ref{tab:descriptive} summarizes the sample composition and observed closure proportions by restaurant category.
\begin{table}[htbp]
\centering
\caption{Restaurant composition and observed closure status.}
\label{tab:descriptive}
\small
\begin{tabular*}{\linewidth}{@{\extracolsep{\fill}}lrrrr@{}}
\toprule
Restaurant category & Total & Active & Closed & Closed (\%) \\
\midrule
Light meal       & 1,090 & 668   & 422   & 38.72 \\
Bar              & 1,178 & 894   & 284   & 24.11 \\
Foreign food     & 1,539 & 1,136 & 403   & 26.19 \\
Cafe and dessert & 823   & 534   & 289   & 35.12 \\
Korean food      & 1,143 & 827   & 316   & 27.65 \\
\midrule
Total            & 5,773 & 4,059 & 1,714 & 29.69 \\
\bottomrule
\end{tabular*}
\end{table}
\subsection{Neighborhood-level urban variables}

To account for the local environment surrounding each restaurant, establishment-level records were linked by address to neighborhood-level measures of socioeconomic conditions, population structure, accessibility, and the commercial environment. Economic variables include average sales, average income, and average consumption within each neighborhood unit, measured in units of 10,000 KRW. 
Population variables describe the residential, workplace, and transient population structure: residential population refers to the number of residents, workplace population to the number of workers, and transient population to the number of people present in an area but not necessarily residing there.
Age-specific population variables include adolescents aged 18 years or younger, young adults aged 19--38 years, middle-aged adults aged 39--63 years, and older adults aged 64 years or older.

Accessibility variables describe transportation and parking conditions, including the number of bus stops, subway stations, and parking facilities (both free and paid). Commercial-environment variables describe the local concentration of leisure, cultural, sports-related, and arts-related facilities, including the number of entertainment facilities, theaters, sports-related businesses, and arts-related businesses. The analysis includes 17 neighborhood-level variables in addition to business size and the four restaurant-category indicators, yielding a total of 22 candidate regression covariates. Table~\ref{tab:variables}
summarizes the survival outcome, establishment-level characteristics, and neighborhood-level
covariates used in the analysis.

\begin{table}[!ht]
\centering
\caption{Summary of variables in the analytic dataset}
\label{tab:variables}
\small
\begin{tabular}{p{0.28\textwidth}p{0.39\textwidth}p{0.25\textwidth}}
\hline
Category & Variables & Unit \\
\hline
Survival information
& Operating duration & Days \\
& Event indicator & 0 = active, 1 = closed \\
\hline
Restaurant characteristics
& Business size & $m^2$ \\
& Restaurant category & Categorical \\
\hline
Economic environment
& Sales & 10,000 KRW \\
& Income & 10,000 KRW \\
& Consumption & 10,000 KRW \\
\hline
Population structure
& Residential population & Persons \\
& Workplace population & Persons \\
& Transient population & Persons \\
& Adolescents & Persons \\
& Young adults & Persons \\
& Middle-aged adults & Persons \\
& Older adults & Persons \\
\hline
Accessibility
& Number of bus stops & Count \\
& Number of subway stations & Count \\
& Number of parking facilities & Count \\
\hline
Commercial environment
& Number of entertainment facilities & Count \\
& Number of theaters & Count \\
& Number of sports-related businesses & Count \\
& Number of arts-related businesses & Count \\
\hline
\end{tabular}
\end{table}

\section{Methodology}

Let $T_i$ denote the true operating duration of restaurant $i$, and let $C_i$ denote its censoring
time. The observed survival outcome is $(Y_i,\delta_i)$, where
\begin{equation*}
    Y_i=\min(T_i,C_i), \qquad \delta_i=I(T_i\leq C_i).
\end{equation*}
Here, $\delta_i=1$ indicates closure and $\delta_i=0$ indicates right censoring. Let
$\xb_i=(x_{i1},\ldots,x_{ip})^\top$ denote the vector of restaurant and neighborhood covariates. We assume non-informative right
censoring conditional on the covariates and the study design. For the mixture model, the censoring mechanism is assumed not to depend additionally on the
latent component after conditioning on these quantities.

\subsection{Cox proportional hazards model}

As a conventional approach to survival regression, we consider the Cox proportional hazards model \citep{cox1972regression}, in which the conditional hazard of business closure is given by
\begin{equation*}
    h(t\mid\xb_i)=h_0(t)\exp(\xb_i^\top\bm{\gamma}),
\end{equation*}
where $h_0(t)$ is an unspecified baseline hazard and $\bm{\gamma}=(\gamma_1,\ldots,\gamma_p)^\top$
is a common regression coefficient vector. Holding the other covariates fixed, $\exp(\gamma_j)$ is
the hazard ratio associated with a one-unit increase in $x_{ij}$. A positive (negative) coefficient
indicates a higher (lower) hazard of business closure under the proportional hazards assumption. The
regression coefficients are estimated by maximizing the partial likelihood, and conventional Wald
tests are used to assess the null hypotheses $H_0:\gamma_j=0$. We also examine the proportional
hazards assumption using a global test. The fitted Cox model provides an overall assessment of covariate associations under a common regression structure. In the present study, its results serve as a conventional benchmark rather than as a screening rule for the subsequent mixture analysis. All covariates are considered as candidates in the subsequent mixture analysis so that associations confined to particular latent components can be investigated.

\subsection{Finite mixture of accelerated failure-time models}

The AFT model directly relates covariates to the logarithm of survival time \citep{wei1992accelerated}. For a single population, it is given by
\begin{equation*}
    \log T_i=\beta_0+\xb_i^\top\betab+\sigma\varepsilon_i,
\end{equation*}
where $\beta_0$ is an intercept, $\betab$ is a vector of regression coefficients, $\sigma>0$ is a scale parameter, and $\varepsilon_i$ is an error term with a specified distribution. A positive (negative) coefficient is associated with longer (shorter) survival time.

To accommodate unobserved heterogeneity, we consider a $K$-component finite mixture of AFT models. Let $Z_i\in\{1,\ldots,K\}$ denote the unobserved component membership of restaurant $i$. Under the log-normal
specification, we have
\begin{equation*}
    \log T_i\mid(Z_i=k,\xb_i)\sim
    N(\mu_k(\xb_i),\sigma_k^2), \qquad
    \mu_k(\xb_i)=\beta_{0k}+\xb_i^\top\betab_k,
\end{equation*}
where $\betab_k=(\beta_{k1},\ldots,\beta_{kp})^\top$ and $\sigma_k>0$. The constant mixing proportions are
\begin{equation*}
    \pi_k=P(Z_i=k\mid\xb_i),\qquad
    \sum_{k=1}^K\pi_k=1,\qquad \pi_k>0.
\end{equation*}
Under this model, the conditional median operating duration in component $k$ is $\exp\{\mu_k(\xb_i)\}$. For a one-unit increase in covariate $j$ within the component, the conditional median survival time is multiplied by $\exp(\beta_{kj})$, with the remaining covariates held fixed. Unlike conventional proportional hazards models with a common regression
structure, the finite-mixture formulation allows
covariate associations to vary across latent components. 

Let $U_i=\log Y_i$ denote the logarithm of observed operating duration. Define $f_k(\cdot\mid\xb_i)$
and $S_k(\cdot\mid\xb_i)$ as the density and survival functions of $\log T_i$ conditional on $Z_i=k$
and $\xb_i$, respectively. In the finite mixture of log-normal AFT models,
\begin{equation*}
    f_k(u\mid\xb_i)=\frac{1}{\sigma_k}
      \phi\!\left(\frac{u-\mu_k(\xb_i)}{\sigma_k}\right),
    \qquad
    S_k(u\mid\xb_i)=1-\Phi\!\left(\frac{u-\mu_k(\xb_i)}{\sigma_k}\right),
\end{equation*}
where $\phi$ and $\Phi$ are the standard normal density and distribution functions, respectively.
Under the assumed non-informative censoring mechanism,
the observed-data log-likelihood for $\Thetab$ is given by
\begin{equation}
    \ell(\Thetab)=\sum_{i=1}^n\log\left[
    \sum_{k=1}^K\pi_k\{f_k(u_i\mid\xb_i)\}^{\delta_i}
    \{S_k(u_i\mid\xb_i)\}^{1-\delta_i}\right],
    \label{eq:likelihood}
\end{equation}
where
\begin{equation*}
    \Thetab=(\pi_1,\ldots,\pi_{K-1},\beta_{01},\ldots,\beta_{0K},
    \betab_1^\top,\ldots,\betab_K^\top,\sigma_1,\ldots,\sigma_K)^\top.
\end{equation*}
The dimension of $\Thetab$ is $K(p+3)-1$.

\subsection{Component-specific variable selection}
\label{sec:penalized_aft}

For component $k$, define the active set by
\begin{equation*}
    A_k=\{j\in\{1,\ldots,p\}:\beta_{kj}\neq 0\}.
\end{equation*}
Our objective is to identify the component-specific active sets
$A_1,\ldots,A_K$ while estimating the mixture parameters, without imposing a common active set or requiring the active sets to be disjoint.

In finite mixtures of regression models, variable selection is particularly challenging because component memberships are unobserved and the relevant covariates may differ across components. Penalized likelihood provides a natural framework for simultaneous
variable selection and parameter estimation
\citep{khalili2007variable,khalili2013regularization}.
Following \citet{shokoohi2019capturing}, we consider the penalized log-likelihood
\begin{equation}
    \ell_{\bm{\lambda}}(\Thetab)=\ell(\Thetab)-
    n\sum_{k=1}^K\pi_k\sum_{j=1}^p p_{\lambda_k}(|\beta_{kj}|),
    \label{eq:penlik}
\end{equation}
where $p_{\lambda_k}(\cdot)$ is a penalty function with
component-specific tuning parameter $\lambda_k$, and
$\bm{\lambda}=(\lambda_1,\ldots,\lambda_K)^\top$.
Let $\widehat{\Thetab}$ denote the resulting penalized maximum likelihood estimate. The estimated active set for component $k$ is then given by
\begin{equation*}
    \widehat A_k=\{j\in\{1,\ldots,p\}:\widehat\beta_{kj}\neq 0\},
\end{equation*}
where zero coefficients are determined according to the numerical zero convention of the implementation. Before fitting the penalized mixture models, covariates are standardized to place them on a comparable scale.

In this study, we primarily employ the SCAD penalty
\citep{fan2001variable}, whose derivative is given by
\begin{equation*}
    p'_{\lambda_k}(v)=\lambda_k I(v\leq\lambda_k)
    +\frac{(a\lambda_k-v)_+}{a-1}I(v>\lambda_k),
    \qquad v>0,\quad a>2.
\end{equation*}
The SCAD penalty induces sparsity while reducing the shrinkage of large coefficients relative to the LASSO penalty.
In particular, $p'_{\lambda_k}(v)=0$ for $v\geq a\lambda_k$.
These properties are desirable for identifying and interpreting component-specific covariate associations.
Moreover, \citet{shokoohi2019capturing} established the oracle property of the penalized maximum likelihood estimator for finite mixtures of AFT models under suitable regularity conditions and appropriate choices of penalty functions and tuning parameters, when the true mixture order is given.

\section{Practical considerations}
\label{sec:practical}

Since the likelihood function of a finite mixture model
can be multimodal, the expectation-maximization (EM)
algorithm \citep{dempster1977maximum} may converge to different local maximizers depending on the initial values. To reduce sensitivity to initialization, we fit the unpenalized model using 10 different sets of initial values for each candidate mixture order $K=1,\ldots,5$.
For each mixture order, we retain the estimates corresponding to the highest observed-data log-likelihood and use them as starting values for penalized estimation under each penalty function.
All mixture models are fitted using the \texttt{fmrs} package \citep{shokoohi2024fmrs}, with the EM convergence tolerance set to $10^{-8}$.

For each penalty function, the component-specific tuning parameters in \eqref{eq:penlik} are selected using the component-wise Bayesian information criterion (BIC) proposed by \citet{shokoohi2024fmrs} and implemented in \texttt{fmrs}. For a given initialization, let $\widetilde{\Thetab}_K$ denote the corresponding unpenalized estimate and $\widetilde\tau_{ik}$ the posterior membership probability evaluated at $\widetilde{\Thetab}_K$ (see \eqref{eq:posterior}). The weighted component log-likelihood is given by
\begin{equation*}
    \ell_k^{w}(\bm{\theta}_k)
    =
    \sum_{i=1}^n\widetilde\tau_{ik}
    \left[
        \delta_i\log f_k(u_i\mid\xb_i)
        +(1-\delta_i)\log S_k(u_i\mid\xb_i)
    \right],
\end{equation*}
where $\bm{\theta}_k=(\beta_{0k},\betab_k^\top,\sigma_k)^\top$.
For a given $\lambda_k$, let
$\widehat{\bm{\theta}}_k(\lambda_k)$ denote the weighted
penalized component estimate obtained by maximizing
\begin{equation*}
    \ell_k^{w}(\bm{\theta}_k)
    -
    n\widetilde\pi_k
    \sum_{j=1}^p p_{\lambda_k}(|\beta_{kj}|),
\end{equation*}
where $\widetilde\pi_k$ is the mixing proportion estimated
from the corresponding unpenalized model.
The component-wise BIC is then defined as
\begin{equation*}
    \mathrm{BIC}_k(\lambda_k)
    =
    -2\ell_k^{w}\{\widehat{\bm{\theta}}_k(\lambda_k)\}
    +|\widehat A_k(\lambda_k)|\log n_k,
\end{equation*}
where $n_k=\sum_{i=1}^n\widetilde\tau_{ik}$ and
\begin{equation*}
    \widehat A_k(\lambda_k)
    =
    \{j\in\{1,\ldots,p\}:
    \widehat\beta_{kj}(\lambda_k)\neq 0\}.
\end{equation*}
Here, $|\widehat A_k(\lambda_k)|$ denotes the number of
selected regression slopes in component $k$.
The tuning parameter $\lambda_k$ is selected by minimizing $\mathrm{BIC}_k(\lambda_k)$ over a prespecified grid of candidate values. The resulting tuning parameters are used to fit the penalized mixture model initialized at $\widetilde{\Thetab}_K$.

Another important issue is the selection of the mixture order. The usual regularity conditions for likelihood ratio tests do not hold for finite-mixture order selection because, under the null hypothesis of a smaller order, an additional mixing proportion may lie on the boundary of the parameter space and the corresponding component parameters are not identifiable.
Consequently, the likelihood ratio statistic does not generally follow its usual asymptotic chi-squared distribution \citep{mclachlan2000finite}.
Information criteria such as BIC have therefore been widely considered for mixture order selection, and the consistency of BIC-based order selection has been established under suitable regularity conditions \citep{Keribin2000}.
For penalized finite mixtures of AFT models, we adopt the
modified BIC proposed by \citet{shokoohi2019capturing}, which is given by
\begin{equation}
    \mathrm{BIC}^*(K)=-2\ell(\widehat{\Thetab}_K)+
    \left\{3K-1+\sum_{k=1}^K|\widehat A_k|\right\}\log n,
    \label{eq:bic}
\end{equation}
where $\widehat{\Thetab}_K$ denotes the retained penalized estimate for a given mixture order $K$. The number of free parameters accounts for $K$ intercepts, $K$ scale parameters, $K-1$ free mixing proportions, and the selected regression slopes. The estimated mixture order is given by
\begin{equation*}
    \widehat K
    =
    \arg\min_{K\in\{1,\ldots,5\}}\mathrm{BIC}^*(K).
\end{equation*}

\citet{shokoohi2019capturing} investigated the finite-sample performance of penalized finite mixture of AFT models with sample sizes of 200, 300, and 700. In their study of mixture order selection, 500 right-censored datasets were generated from a two-component AFT mixture for each simulation setting.
The reported correct selection rates ranged from approximately 60\% to 96\%, depending on the sample size, censoring level, and penalty function. Given the substantially larger sample size in our study ($n=5,773$), we expect more reliable mixture order selection under comparable conditions. To assess the
sensitivity of mixture order selection to the choice of penalty function, we compare $\mathrm{BIC}^*(K)$ for $K=1,\ldots,5$ under SCAD, LASSO, adaptive LASSO, MCP, and SICA.

\section{Data analysis}

\subsection{Conventional survival analysis}

We first fitted a Cox proportional hazards model to the entire dataset using all 22 regression covariates, including four indicator variables for restaurant category. The global test of the proportional hazards assumption yielded a test statistic of 28.4427 with 22 degrees of freedom ($p=0.1615$), providing no evidence against proportional hazards at the 5\% significance level. Table~\ref{tab:cox_results} summarizes the fitted model. Business size, the indicators for bar, foreign-food, and Korean-food restaurants, and neighborhood sales were statistically significant at the 5\% level. Their negative estimated coefficients indicate lower closure hazards, with light-meal restaurants serving as the reference category. Most neighborhood-level covariates, in contrast, did not exhibit statistically significant associations with closure hazards. Although these results summarize covariate associations under a common regression structure, such a structure may obscure heterogeneity across latent subpopulations.
We therefore investigate component-specific covariate
associations using finite mixtures of AFT models.

\begin{table}[!ht]
\centering
\caption{Cox proportional hazards regression for restaurant closure.}
\label{tab:cox_results}
\small
\renewcommand{\arraystretch}{1.0}
\setlength{\tabcolsep}{4pt}
\begin{tabular*}{\linewidth}{@{\extracolsep{\fill}}lrrrr@{}}
\toprule
Covariate & Estimate & SE & HR & $p$-value \\
\midrule
\multicolumn{5}{@{}l}{\textit{Restaurant characteristics}} \\
\quad Business size & $-0.0046$ & $5.2900\times 10^{-4}$ & 0.9954 & $\bm{<0.0001}$ \\
\quad Bar & $-0.3983$ & $0.0781$ & 0.6715 & $\bm{<0.0001}$ \\
\quad Foreign food & $-0.2483$ & $0.0711$ & 0.7801 & \textbf{0.0005} \\
\quad Cafe and dessert & $-0.0442$ & $0.0779$ & 0.9567 & 0.5699 \\
\quad Korean food & $-0.2622$ & $0.0755$ & 0.7694 & \textbf{0.0005} \\
\addlinespace[3pt]
\multicolumn{5}{@{}l}{\textit{Economic environment}} \\
\quad Sales & $-3.9295\times 10^{-5}$ & $1.4231\times 10^{-5}$ & 1.0000 & \textbf{0.0058} \\
\quad Income & $2.5644\times 10^{-4}$ & $2.0910\times 10^{-4}$ & 1.0003 & 0.2201 \\
\quad Consumption & $-4.5930\times 10^{-5}$ & $1.9612\times 10^{-4}$ & 1.0000 & 0.8148 \\
\addlinespace[3pt]
\multicolumn{5}{@{}l}{\textit{Population structure}} \\
\quad Residential population & $4.2322\times 10^{-6}$ & $7.5819\times 10^{-6}$ & 1.0000 & 0.5767 \\
\quad Workplace population & $-2.5696\times 10^{-6}$ & $4.5568\times 10^{-6}$ & 1.0000 & 0.5728 \\
\quad Transient population & $-4.5259\times 10^{-7}$ & $6.6705\times 10^{-7}$ & 1.0000 & 0.4975 \\
\quad Adolescents & $4.0938\times 10^{-5}$ & $4.5912\times 10^{-5}$ & 1.0000 & 0.3726 \\
\quad Young adults & $-9.0630\times 10^{-6}$ & $2.0135\times 10^{-5}$ & 1.0000 & 0.6526 \\
\quad Middle-aged adults & $-3.0880\times 10^{-5}$ & $4.3641\times 10^{-5}$ & 1.0000 & 0.4792 \\
\quad Older adults & $-3.2995\times 10^{-6}$ & $4.4214\times 10^{-5}$ & 1.0000 & 0.9405 \\
\addlinespace[3pt]
\multicolumn{5}{@{}l}{\textit{Accessibility}} \\
\quad Bus stops & $0.0014$ & $9.9224\times 10^{-4}$ & 1.0014 & 0.1562 \\
\quad Subway stations & $0.0209$ & $0.0384$ & 1.0211 & 0.5865 \\
\quad Parking facilities & $0.0024$ & $0.0096$ & 1.0024 & 0.7987 \\
\addlinespace[3pt]
\multicolumn{5}{@{}l}{\textit{Commercial environment}} \\
\quad Entertainment facilities & $5.9760\times 10^{-4}$ & $0.0026$ & 1.0006 & 0.8169 \\
\quad Theaters & $-0.0028$ & $0.0033$ & 0.9972 & 0.3932 \\
\quad Sports-related businesses & $0.0045$ & $0.0025$ & 1.0045 & 0.0766 \\
\quad Arts-related businesses & $0.0035$ & $0.0057$ & 1.0035 & 0.5441 \\
\bottomrule
\end{tabular*}
\par\smallskip
\begin{minipage}{\linewidth}
\footnotesize
SE, standard error; HR, hazard ratio.
Light meal is the reference restaurant category.
Boldface denotes nominal $p<0.05$.
\end{minipage}
\end{table}

\subsection{Penalized finite mixture of AFT analysis}

For each candidate mixture order $K=1,\ldots,5$, we fitted the penalized mixture models under the five penalty functions considered in Section~\ref{sec:practical}. Table~\ref{tab:bic_penalties} reports the values of
$\mathrm{BIC}^*(K)$ in \eqref{eq:bic} for the retained fits. For all five penalty functions, the minimum reported BIC is attained at $K=3$, providing empirical support for the three-component specification. We therefore retain the SCAD-penalized three-component model ($\widehat K_{\mathrm{SCAD}}=3$) for the subsequent analysis.

\begin{table}[!ht]
\centering
\caption{BIC values for candidate mixture orders under five penalty functions.}
\label{tab:bic_penalties}
\small
\begin{tabular*}{\linewidth}{@{\extracolsep{\fill}}crrrrr@{}}
\toprule
& \multicolumn{5}{c}{Penalty function} \\
\cmidrule(l){2-6}
$K$ & SCAD & LASSO & Adaptive LASSO & MCP & SICA \\
\midrule
1 & 7441.78 & 7419.92 & 7526.29 & 7417.70 & 7434.93 \\
2 & 7101.82 & 7077.12 & 7162.47 & 7075.77 & 7078.17 \\
3 & \textbf{6936.73} & \textbf{6978.69} & \textbf{7041.27} & \textbf{6938.73} & \textbf{6989.28} \\
4 & 7026.10 & 7005.63 & 7052.17 & 6962.54 & 7008.77 \\
5 & 7110.08 & 7016.04 & 7056.19 & 7017.11 & 7037.21 \\
\midrule
Selected $K$ & 3 & 3 & 3 & 3 & 3 \\
\bottomrule
\end{tabular*}
\par\smallskip
\begin{minipage}{\linewidth}\footnotesize Boldface indicates the minimum reported BIC within each penalty function.\end{minipage}
\end{table}

After selecting the mixture order $\widehat K$ and the component-specific active sets $\widehat A_1,\ldots,\widehat A_{\widehat K}$ under SCAD, we refit the mixture model by maximizing \eqref{eq:likelihood} subject to $\beta_{kj}=0$ for $j\notin\widehat A_k$. The resulting restricted maximum likelihood estimate, denoted by $\breve{\Thetab}$, is obtained by jointly estimating the remaining free parameters using the full censored dataset. This refitting step reduces shrinkage of the retained coefficients. To quantify estimation uncertainty, we construct 95\% percentile bootstrap confidence intervals using 500 nonparametric bootstrap samples stratified by restaurant category, preserving the
observed sample size in each category. For each bootstrap sample, we refit the mixture model using the fitted SCAD estimates for initialization, with the selected mixture order and active sets held fixed and component labels kept consistent. The intervals are obtained from the 2.5th and 97.5th percentiles of the bootstrap estimates, conditional on the selected mixture order and component-specific active sets.

Table~\ref{tab:regression_results} presents the selected covariates, restricted maximum likelihood estimates, and percentile bootstrap confidence intervals for each component. Of the 22 candidate slopes, nine, one, and zero are selected in Components 1, 2, and 3, respectively. In particular, the estimated active sets satisfy
\begin{equation*}
    \widehat A_3=\varnothing\subsetneq\widehat A_2\subsetneq\widehat A_1.
\end{equation*}
Business size is the only covariate selected in more than one component. Component 1 retains both establishment-level and neighborhood-level covariates, whereas Component 2 retains only business size. Component 3 has an intercept-only regression structure, with a fitted survival distribution that is constant across covariate values within this component.

\begin{table}[!ht]
\centering
\caption{Component-specific estimates after SCAD selection, with 95\% bootstrap confidence intervals.}
\label{tab:regression_results}
\small
\setlength{\tabcolsep}{4pt}
\begin{tabular*}{\linewidth}{@{\extracolsep{\fill}}lccc@{}}
\toprule
& \multicolumn{3}{c}{Latent component} \\
\cmidrule(l){2-4}
Covariate & 1 & 2 & 3 \\
\midrule
Intercept & \makecell{6.7011\\{\footnotesize [6.5896, 6.8146]}} & \makecell{7.3584\\{\footnotesize [7.2821, 7.4284]}} & \makecell{7.3510\\{\footnotesize [7.3415, 7.3609]}} \\
\addlinespace
\multicolumn{4}{@{}l}{\textit{Restaurant characteristics}} \\
\quad Business size & \makecell{0.1562\\{\footnotesize [0.1002, 0.2287]}} & \makecell{0.5848\\{\footnotesize [0.4317, 0.7308]}} & -- \\
\quad Bar & \makecell{0.3708\\{\footnotesize [0.2341, 0.5206]}} & -- & -- \\
\quad Foreign food & \makecell{0.2152\\{\footnotesize [0.1004, 0.3343]}} & -- & -- \\
\quad Korean food & \makecell{0.2076\\{\footnotesize [0.0660, 0.3463]}} & -- & -- \\
\addlinespace
\multicolumn{4}{@{}l}{\textit{Neighborhood characteristics}} \\
\quad Income & \makecell{$-0.1316$\\{\footnotesize [$-0.1826$, $-0.0808$]}} & -- & -- \\
\quad Workplace population & \makecell{0.1158\\{\footnotesize [0.0501, 0.1830]}} & -- & -- \\
\quad Middle-aged adults & \makecell{0.1224\\{\footnotesize [0.0296, 0.2271]}} & -- & -- \\
\quad Bus stops & \makecell{$-0.1474$\\{\footnotesize [$-0.2332$, $-0.0581$]}} & -- & -- \\
\quad Sports-related businesses & \makecell{$-0.1151$\\{\footnotesize [$-0.1850$, $-0.0513$]}} & -- & -- \\
\midrule
Number of selected variables & 9 & 1 & 0 \\
\bottomrule
\end{tabular*}
\par\smallskip
\begin{minipage}{\linewidth}\footnotesize  Only covariates selected in at least one component are displayed and dashes indicate coefficients constrained to zero after selection. \end{minipage}
\end{table}

All reported bootstrap confidence intervals for the selected slopes exclude zero. The time ratio $\exp(\breve\beta_{kj})$ describes the multiplicative change in conditional median operating duration
for a one-standard-deviation increase in a numerical covariate or a change from the reference restaurant category to the indicated category, holding the remaining covariates and component membership fixed. For business size, the estimated time ratios in Components 1 and 2 are
1.1690 and 1.7946, respectively, corresponding to increases of 16.9\% and 79.5\%. The estimated coefficient is substantially larger in Component 2
(0.5848 versus 0.1562), indicating heterogeneity in the estimated association between business size and operating duration. Three restaurant-category indicators are retained in Component 1: the estimated conditional median operating durations of bars, foreign-food restaurants, and Korean-food restaurants are approximately 44.9\%, 24.0\%, and 23.1\% longer than those of light-meal restaurants, respectively.

Neighborhood characteristics are selected only in Component 1. For workplace population and middle-aged population, a one-standard-deviation increase corresponds to an estimated increase of 12.3\% and 13.0\%, respectively, in conditional median operating duration.
In contrast, neighborhood income, the number of bus stops, and the number of sports-related businesses have estimated time ratios of 0.8766, 0.8629, and 0.8912, respectively, corresponding to decreases of approximately 12.3\%, 13.7\%, and 10.9\% per standard deviation.

Compared with the conventional Cox analysis, business size and three restaurant-category indicators are statistically significant in the Cox regression and are also retained in at least one AFT component. The five neighborhood characteristics selected in Component 1 are not statistically significant in the Cox analysis, whereas neighborhood sales is significant in the Cox model but is not selected in any AFT component. Although the two approaches differ in their modeling and inferential frameworks, these results illustrate the value of examining component-specific covariate associations alongside those obtained under a common regression structure.

\subsection{Characterization of latent components}

To characterize the latent components, we assign each restaurant to a component based on its fitted posterior membership probabilities. Under the mixture model, the posterior membership probability for restaurant $i$ and component $k$ is
\begin{equation}
    \tau_{ik}=\frac{\pi_k\{f_k(u_i\mid\xb_i)\}^{\delta_i}
    \{S_k(u_i\mid\xb_i)\}^{1-\delta_i}}
    {\sum_{r=1}^K\pi_r\{f_r(u_i\mid\xb_i)\}^{\delta_i}
    \{S_r(u_i\mid\xb_i)\}^{1-\delta_i}}.
    \label{eq:posterior}
\end{equation}
Each restaurant is assigned to the component with the largest fitted posterior membership probability,
$\widehat Z_i=\operatorname*{arg\,max}_{1\leq k\leq\widehat K}
\widehat\tau_{ik}$.
Based on these assignments, we characterize the latent components in terms of their observed survival patterns, covariate profiles, restaurant category composition, and geographical distributions.

\begin{figure}[ht]
    \centering
    \includegraphics[width=0.43\linewidth]{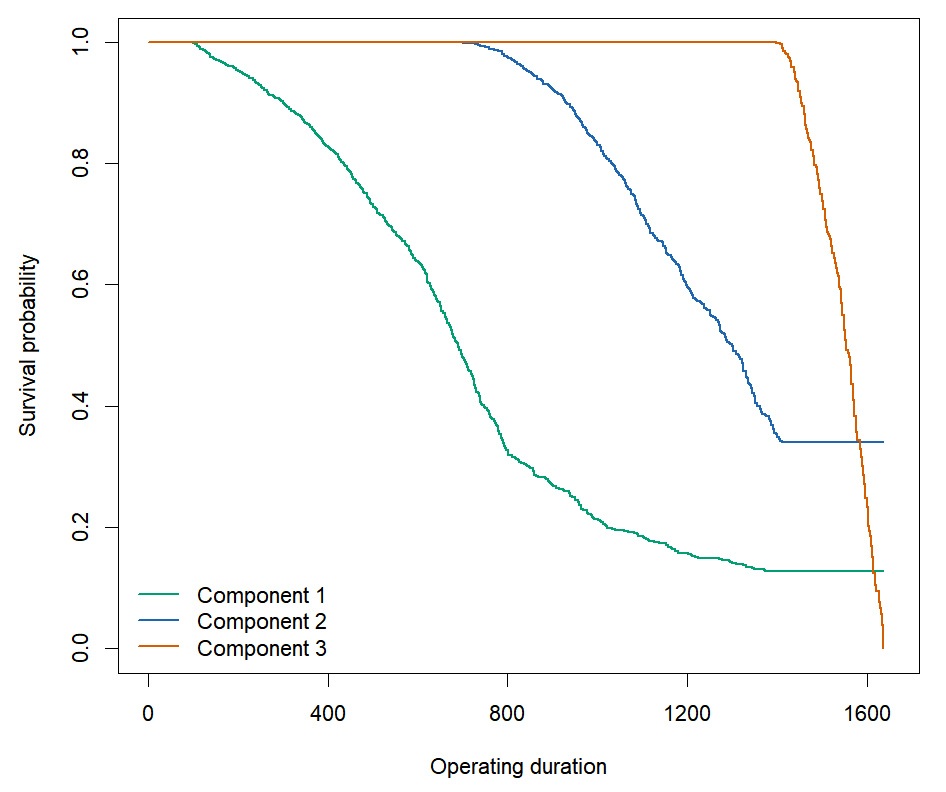}
    \caption{Kaplan--Meier curves by posterior-assigned component under the penalized three-component mixture of AFT models.}
    \label{fig:km_component}
\end{figure}

Table~\ref{tab:status_by_component} summarizes the observed survival experience of the assigned groups. Component 1 has the highest observed closure proportion (39.71\%) and the shortest mean observed operating
duration (477.96 days), whereas Component 3 has the lowest observed closure proportion (16.70\%) and the longest mean observed operating duration (1,263.88 days), with Component 2 lying between these two groups. Figure~\ref{fig:km_component} further illustrates these differences through the Kaplan--Meier curves for the assigned groups. The curve for Component 1 begins to decline earlier than that for Component 2, while the curve for Component 3 remains near one until late in the follow-up period, when it declines sharply.

\begin{table}[!ht]
\centering
\caption{Descriptive characteristics of restaurants by assigned component.}
\label{tab:status_by_component}
\small
\begin{tabular*}{\linewidth}{@{\extracolsep{\fill}}lrrr@{}}
\toprule
& \multicolumn{3}{c}{Assigned component} \\
\cmidrule(l){2-4}
Characteristic & 1 & 2 & 3 \\
\midrule
Number of restaurants & 2,508 & 1,948 & 1,317 \\
Assigned proportion (\%) & 43.44 & 33.74 & 22.81 \\
\addlinespace
Closed & 996 & 498 & 220 \\
Active & 1,512 & 1,450 & 1,097 \\
Observed closure (\%) & 39.71 & 25.56 & 16.70 \\
\addlinespace
Mean observed duration (days) & 477.96 & 940.91 & 1,263.88 \\
\bottomrule
\end{tabular*}
\par\smallskip
\end{table}

To further characterize the assigned groups, we compare the means of observed operating duration and numerical covariates using one-way analysis of variance (ANOVA).
The resulting $p$-values are adjusted for the 19 comparisons using the Holm method. In conducting these comparisons, we treat the estimated component memberships as known. However, since component assignments are determined from the observed data, the conventional assumptions underlying ANOVA may not hold.
We therefore interpret the adjusted $p$-values as exploratory measures of differences among the assigned groups.

Table~\ref{tab:covariate_means_by_component} summarizes the results. Mean business size is largest in Component 1 (92.50~m$^2$), followed by Components 2 (84.97~m$^2$) and 3 (46.29~m$^2$).
Thus, the group with the smallest mean business size has the longest mean observed operating duration. Ten neighborhood variables have adjusted $p$-values below 0.05, and for all ten variables, the means are highest in Component 2 and lowest in Component 3. Restaurants in Component 2 tend to be located in neighborhoods with higher income and consumption, larger residential and transient populations, and more bus stops, parking facilities, and arts-related businesses, with Component 1 occupying an intermediate position.

\begin{table}[hp]
\centering
\caption{Means of observed operating duration and numerical covariates, with Holm-adjusted ANOVA $p$-values by assigned component.}
\label{tab:covariate_means_by_component}
\small
\setlength{\tabcolsep}{4pt}
\begin{tabular*}{\linewidth}{@{\extracolsep{\fill}}lrrrr@{}}
\toprule
& \multicolumn{3}{c}{Assigned component} & \\
\cmidrule(lr){2-4}
Variable & 1 & 2 & 3 & Adjusted $p$-value \\
\midrule
\multicolumn{5}{@{}l}{\textit{Survival outcome}} \\
\quad Operating duration (days) & 477.96 & 940.91 & 1,263.88 & $\bm{<0.0001}$ \\
\addlinespace[3pt]
\multicolumn{5}{@{}l}{\textit{Restaurant characteristics}} \\
\quad Business size & 92.50 & 84.97 & 46.29 & $\bm{<0.0001}$ \\
\addlinespace[3pt]
\multicolumn{5}{@{}l}{\textit{Economic environment}} \\
\quad Sales & 3,249.96 & 3,342.72 & 3,244.45 & 0.5754 \\
\quad Income & 3,541.36 & 3,617.66 & 3,523.31 & $\bm{<0.0001}$ \\
\quad Consumption & 2,105.44 & 2,177.64 & 2,081.31 & $\bm{<0.0001}$ \\
\addlinespace[3pt]
\multicolumn{5}{@{}l}{\textit{Population structure}} \\
\quad Residential population & 22,272.95 & 23,643.07 & 21,910.11 & \textbf{0.0005} \\
\quad Workplace population & 16,609.58 & 15,909.10 & 15,370.88 & 0.0806 \\
\quad Transient population & 141,670.09 & 147,363.20 & 129,914.29 & \textbf{0.0031} \\
\quad Adolescents & 3,788.82 & 4,318.30 & 3,726.30 & \textbf{0.0003} \\
\quad Young adults & 6,238.75 & 6,526.37 & 6,065.32 & \textbf{0.0208} \\
\quad Middle-aged adults & 9,201.86 & 9,948.67 & 9,181.21 & \textbf{0.0022} \\
\quad Older adults & 4,682.28 & 4,856.68 & 4,734.26 & 0.2552 \\
\addlinespace[3pt]
\multicolumn{5}{@{}l}{\textit{Accessibility}} \\
\quad Bus stops & 59.86 & 65.92 & 57.22 & \textbf{0.0038} \\
\quad Subway stations & 0.64 & 0.61 & 0.64 & 0.5754 \\
\quad Parking facilities & 3.27 & 3.40 & 2.84 & \textbf{0.0063} \\
\addlinespace[3pt]
\multicolumn{5}{@{}l}{\textit{Commercial environment}} \\
\quad Entertainment facilities & 24.11 & 24.91 & 23.28 & 0.2552 \\
\quad Theaters & 11.87 & 12.65 & 11.18 & 0.2038 \\
\quad Sports-related businesses & 31.12 & 32.71 & 30.80 & 0.0806 \\
\quad Arts-related businesses & 4.86 & 5.23 & 3.84 & \textbf{0.0004} \\
\bottomrule
\end{tabular*}
\par\smallskip
\begin{minipage}{\linewidth}\footnotesize Means are on the original measurement scales
(Table~\ref{tab:variables}).
Operating duration includes right-censored observations.
Boldface indicates Holm-adjusted $p$-values below 0.05.\end{minipage}
\end{table}

These covariate profiles complement the regression results in Table~\ref{tab:regression_results}.
Although Component 2 has the highest mean income and number of bus stops, both variables are negatively associated with operating duration only in Component 1 under the fitted model. Consumption also differs across the assigned groups but is not retained in any component.
Conversely, workplace population and the number of sports-related businesses are retained in Component 1 despite having adjusted ANOVA $p$-values above 0.05. The positive coefficients for business size in Components 1 and 2 likewise describe within-component rather than between-group associations. These results show that the covariates characterizing the assigned groups need not coincide with those associated with operating duration within a component.

\begin{figure}[!htbp]
    \centering
    \includegraphics[width=0.7\linewidth]{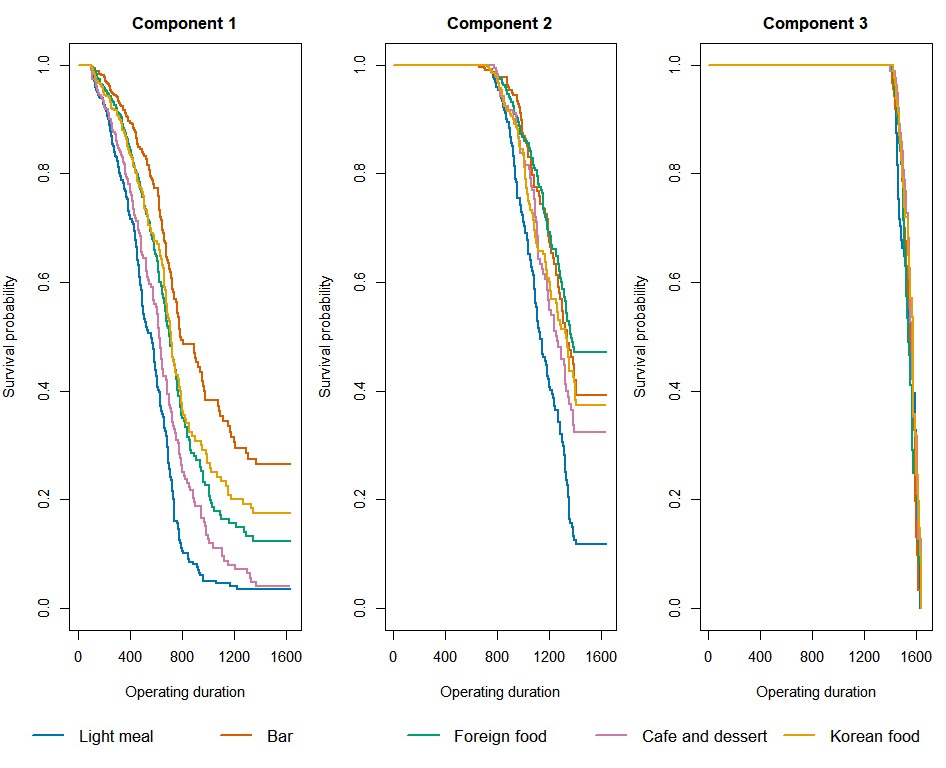}
    \caption{Kaplan--Meier curves by restaurant category within each assigned component.}
    \label{fig:km_category_component}
\end{figure}

Restaurant categories also provide a basis for characterizing the assigned groups. As shown in Table~\ref{tab:category_by_component}, all five categories are represented in each group, with foreign-food restaurants forming the largest category in all three. Bars account for a larger share of Component 1 (23.72\%) than Component 2 (16.07\%), whereas the proportion of light-meal restaurants increases from Component 1 to Component 3. Figure~\ref{fig:km_category_component} compares the Kaplan--Meier curves by restaurant category within each assigned group. In Component 1, bars generally exhibit higher survival probabilities, whereas the curves for light-meal and cafe and dessert restaurants decline more rapidly. In Component 2, light-meal restaurants exhibit the most pronounced decline, while foreign-food restaurants tend to have higher survival probabilities toward the end of follow-up. In Component 3, the five curves are closely aligned.

\begin{table}[htbp]
\centering
\caption{Restaurant category composition by assigned component (\%).}
\label{tab:category_by_component}
\small
\begin{tabular*}{\linewidth}{@{\extracolsep{\fill}}lrrr@{}}
\toprule
& \multicolumn{3}{c}{Assigned component} \\
\cmidrule(l){2-4}
Restaurant category & 1 & 2 & 3 \\
\midrule
Light meal & 15.99 & 20.43 & 22.10 \\
Bar & 23.72 & 16.07 & 20.50 \\
Foreign food & 27.71 & 27.72 & 23.08 \\
Cafe and dessert & 12.40 & 15.40 & 16.10 \\
Korean food & 20.18 & 20.38 & 18.22 \\
\bottomrule
\end{tabular*}
\end{table}

\begin{figure}[!htbp]
    \centering
    \includegraphics[width=1\linewidth]{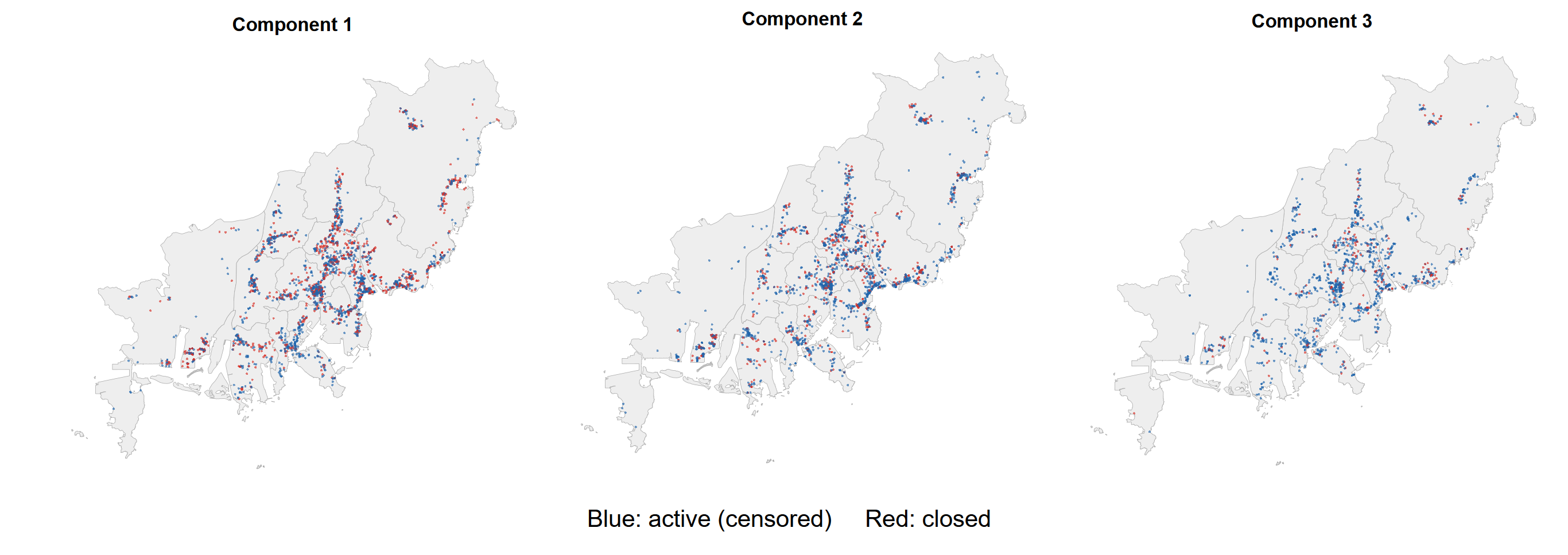}
    \caption{Spatial distribution of restaurants by assigned component in Busan. Blue and red
    points indicate active (right-censored) and closed restaurants, respectively.}
    \label{fig:spatial_component}
\end{figure}

Figure~\ref{fig:spatial_component} shows that the assigned groups are distributed across Busan with substantial geographical overlap. Despite their differing covariate profiles, the groups are not clearly separated spatially. The presence of all restaurant categories in each group and the overlapping geographical distributions suggest that the latent components capture patterns of heterogeneity beyond predefined restaurant categories and geographical groupings.

\FloatBarrier

\section{Discussion}
\label{sec:discussion}

This study investigates latent heterogeneity in early-stage restaurant survival in Busan from the perspective of regression clustering, using penalized finite mixture of AFT models to identify subpopulations characterized by distinct regression structures. The three-component model selected under SCAD exhibits nested active sets, with the largest active set corresponding to the group with the highest observed closure proportion. The coefficient for business size also differs substantially between the two components in which it is retained. Moreover, the five neighborhood characteristics selected in Component 1 are not statistically significant in the conventional Cox analysis. These results illustrate how a common regression structure may obscure heterogeneous covariate associations.

The positive associations between business size and operating duration in Components 1 and 2 may reflect differences in operating capacity, including seating capacity and flexibility in service provision.
The longer estimated conditional median operating durations of bars, foreign-food restaurants, and Korean-food restaurants relative to light-meal restaurants in Component 1 may reflect differences in demand, service formats, and operating conditions across restaurant types. At the neighborhood level, the positive associations with workplace population and middle-aged population in this component may reflect opportunities to attract customers from the local working and residential populations.

The negative associations observed in Component 1 may reflect other aspects of the local commercial environment. Although higher neighborhood income may indicate greater purchasing power, it may also coexist with higher rents, stronger competition, and higher consumer expectations. Similarly, a larger number of bus stops may indicate better transport accessibility as well as greater commercial intensity, where increased customer exposure may be accompanied by competitive pressures. The negative association with the number of sports-related businesses may reflect differences in the composition
of local commercial activity. Further information on customer composition, rents, and competition would help clarify the mechanisms underlying these associations.

The characteristics of the assigned groups provide a complementary perspective on the regression results. Restaurants assigned to Component 2 are located, on average, in neighborhoods with higher values of several economic, population, and accessibility measures, even though business size is the only covariate selected in this component. Component 3 has the smallest mean business size but the longest mean observed operating duration. These between-group differences should be distinguished from the covariate associations estimated within each component. Furthermore, the geographical overlap among the assigned groups and the representation of all five restaurant categories in each group suggest that the identified heterogeneity is not simply characterized by geographical location or restaurant category.

The opening-cohort design and eligibility criteria limit the generalizability of the findings to other periods and locations, and the exclusion of establishments whose information could not be reliably verified may introduce selection bias. The available follow-up also restricts conclusions about longer-term survival. Despite the additional establishment-level information collected by the authors, reliable information on further characteristics, including chain affiliation, was difficult to obtain.
The absence of unique establishment identifiers prevented independent verification of duplicate records, and repeated ventures by the same owner could not be identified. Differences in business conditions between opening years and causes of closure were also not explicitly accounted for. More detailed records and longer follow-up would allow these issues to be examined in future studies.

Several methodological extensions are worth considering. Potential dependence among restaurants within the same neighborhood may affect statistical inference, motivating the incorporation of neighborhood-specific random effects into the finite mixture of AFT framework. Another issue
is the assumption of normal errors within each component, which is difficult to assess in the presence of unobserved component memberships and right censoring. Departures from normality may affect mixture order selection and component-specific variable selection. Semiparametric approaches based on flexible scale-mixture error distributions, developed for finite mixtures of regressions \citep{oh2024semiparametric} and AFT models \citep{seo2023accelerated,oh2026adaptive}, could be extended to accommodate penalized finite mixture of AFT models.

A complementary extension is to relax the assumption of constant mixing proportions by allowing component membership probabilities to depend on the covariates. This can be achieved through the mixture-of-experts framework \citep{mirfarah2021mixture,mirfarah2025robust,
khalili2025estimation,hwang2025mixture} or the cluster-weighted modeling framework \citep{ingrassia2012local,ingrassia2015generalized,
punzo2017robust,gallaugher2022multivariate,
papastamoulis2026bayesian}.
While the former directly models the mixing proportions as functions of the covariates, the latter jointly models the covariate distribution and the conditional survival distribution within each component.
These extensions would allow us to investigate whether the
characteristics associated with component membership coincide with those associated with operating duration within components.

From an applied perspective, the findings suggest that uniform restaurant support strategies may not fully accommodate the heterogeneous conditions associated with early-stage survival.
Establishment-level support addressing business scale and operating conditions may need to be complemented by assessments of the surrounding customer base, accessibility, and commercial environment.
Future studies could examine how support needs vary among restaurants with distinct survival patterns and whether differentiated support strategies are beneficial. Such evidence could inform the development of more targeted approaches to supporting newly established restaurants and managing local commercial districts in Busan.

\bibliographystyle{apalike}
\bibliography{references}
\end{document}